\documentclass[fleqn,usenatbib]{mnras}

\usepackage{newtxtext,newtxmath}
\usepackage[T1]{fontenc}

\DeclareRobustCommand{\VAN}[3]{#2}
\let\VANthebibliography\thebibliography
\def\thebibliography{\DeclareRobustCommand{\VAN}[3]{##3}\VANthebibliography}

\usepackage{graphicx}
\usepackage{amsmath}
\usepackage{xspace}
\usepackage{hyperref}
\usepackage{placeins}  
\newcommand{\tcm}{21\,cm\xspace}
\newcommand{\nhat}{\hat{\mathbf n}}

\newcommand{\hmpc}{h\,\mathrm{Mpc}^{-1}}
\newcommand{\mpch}{h^{-1}\,\mathrm{Mpc}}

\title[kSZ reconstruction from 21-cm maps]{Probing the Epoch of Reionization by reconstructing the velocity contribution to the patchy kSZ signal from 21-cm maps}

\author[J. Bottema et al.]{
Jelte Bottema,$^{1,2}$\thanks{E-mail: j.bottema@rug.nl}
Saleem Zaroubi,$^{1,3}$
P.~Daniel Meerburg,$^{4}$
Yin-Zhe Ma$^{2}$
and Raghunath Ghara$^{5}$
\\
$^{1}$Kapteyn Astronomical Institute, University of Groningen, P.O. Box 800, 9700 AV Groningen, The Netherlands\\
$^{2}$Department of Physics, Stellenbosch University, Matieland 7602, South Africa\\
$^{3}$Department of Natural Sciences, Open University of Israel, P.O. Box 808, Ra'anana 4353701, Israel\\
$^{4}$Van Swinderen Institute for Particle Physics and Gravity, University of Groningen, Nijenborgh 4, 9747 AG Groningen, The Netherlands\\
$^{5}$Department of Physics, Indian Institute of Technology Kharagpur, Kharagpur 721 302, India
}

\date{Accepted XXX. Received YYY; in original form ZZZ}
\pubyear{\the\year{}}

\begin{document}
\label{firstpage}
\pagerange{\pageref{firstpage}--\pageref{lastpage}}
\maketitle

\begin{abstract}
Distinguishing between different reionization histories requires observables that are sensitive to the timing and morphology of the Epoch of Reionization (EoR). We present a method to reconstruct redshift-dependent line-of-sight velocity fields from the \tcm signal and use them to construct patchy kinematic Sunyaev--Zel'dovich (kSZ) maps that can be cross-correlated with kSZ tracers in CMB observations. Unlike approaches that square the kSZ field to remove velocity sign cancellations, our method preserves the velocity sign, enabling a field-level first-order cross-correlation. As reionization progresses, this cross-correlation changes sign when ionization fluctuations begin to dominate the \tcm signal. The evolution of the cross-correlator is sensitive to differences in EoR models. This proof-of-concept study demonstrates that \tcm-based kSZ reconstruction provides a promising avenue for probing the timing and duration of the EoR, exemplifying the value of cross-correlating \tcm with independent tracers.

\end{abstract}




\section{Introduction}
\label{sec:intro}

The Universe has evolved from the hot Big Bang to its present state through a sequence of distinct epochs, each governed by different physical processes. During the Epoch of Reionization (EoR), the first astrophysical sources ionized the neutral intergalactic medium (IGM). The EoR remains one of the least well-constrained periods in cosmic history \citep{Furlanetto2006, Pritchard:2011xb, zaroubi2012epoch}, yet it is of interest as it marks the emergence of the first astrophysical objects and the end of the cosmic dark ages. The timing, duration, and morphology of reionization provide valuable insight into early structure formation and place constraints on cosmology \citep{barkana2001beginning, McQuinn2006, mao2008cosmological, Sitwell2014, liu2016cosmological, chen2016primordial}.

The most direct observational probe of the EoR is the \tcm line of neutral hydrogen, arising from the hyperfine transition of the hydrogen ground state. Measurements of this signal offer a direct means of mapping the spatial distribution of neutral gas during reionization \citep{Furlanetto2006, morales2010reionization, Pritchard:2011xb}. Over the past decade, low-frequency radio interferometers have placed upper limits on the \tcm power spectrum. At $2\sigma$, the Low-Frequency Array (LOFAR; \citealt{van2013lofar}) has reached $\Delta^2_{21} < (54.3\,\mathrm{mK})^2$ at $k = 0.076\,\hmpc$ and $z \approx 9.1$ \citep{mertens2025deeper}, the Murchison Widefield Array (MWA; \citealt{tingay2013murchison}) reports $\Delta^2_{21} \leq (30.2\,\mathrm{mK})^2$ at $k = 0.18\,\hmpc$ and $z = 6.5$ \citep{nunhokee2025limits}, and the Hydrogen Epoch of Reionization Array (HERA) Phase~I observations yield $\Delta^2_{21}$ $\leq 457\,\mathrm{mK}^2$ at $k = 0.34\,\hmpc$ and $z = 7.9$ \citep{abdurashidova2023improved}, sufficient to rule out cold reionization scenarios in which the intergalactic medium remains unheated at the adiabatic cooling limit. HERA Phase~II observations now cover $5.6 \leq z \leq 24.4$ \citep{abdurashidova2026first}, and deeper limits are anticipated as more data are analysed. The Square Kilometre Array \citep{dewdney2009square, mellema2013reionization, braun2019skaperformance} is expected to achieve a direct detection of the \tcm power spectrum. Nevertheless, robust detection remains challenging due to strong foreground contamination from Galactic synchrotron and free--free emission, extragalactic radio sources, and instrumental systematics that couple to these bright foregrounds.

Complementary information about the EoR is encoded in secondary anisotropies of the cosmic microwave background (CMB) \citep{penzias1965measurement}, such as the kinematic Sunyaev--Zel'dovich effect (kSZ; \citealt{sunyaev1980velocity, birkinshaw1999sunyaev}). The kSZ effect arises from Doppler shifts of CMB photons due to Thomson scattering off free electrons with bulk velocities along the line of sight. It probes the momentum field of ionized baryons and offers a powerful window into structure formation across cosmic time \citep{ostriker1986ov, bhattacharya2008dark, ma2014dark, mueller2015constraints, alonso2016reconstructing, bianchini2016kinetic, madhavacheril2019cosmology, kuruvilla2022cosmology,Yuwen2026}. The total kSZ signal includes a \textit{patchy} component sourced during the EoR by the inhomogeneous evolution of ionized bubbles, and a \textit{homogeneous} contribution arising after reionization from fluctuations in the distribution of baryons. Separating these two contributions is a key challenge; approaches based on kSZ tomography and the bispectrum have been proposed to disentangle them using cross-correlations with large-scale structure surveys \citep{smith2017detecting}. Constraints on the EoR have also been explored by combining the kSZ with 21\,cm global signal measurements \citep{begin2022joint}, highlighting the synergy between CMB and radio probes of reionization.

In this work, we focus on the patchy kSZ signal, which encodes information about the timing and duration of the EoR as well as the dynamics of ionized regions during this period. The patchy kSZ contribution traces the morphology of ionized bubbles and approximately follows the shape of the matter power spectrum on scales corresponding to typical bubble sizes \citep{cooray2001non, santos2003small, zahn2005influence, park2013kinetic}. It arises from spatial fluctuations in the ionized fraction and is therefore highly sensitive to the inhomogeneous nature of reionization. The overall amplitude of the patchy kSZ signal scales with both the duration and morphology of reionization; extended ionization histories or broad bubble size distributions lead to increased integrated kSZ power \citep{zahn2012cosmic, natarajan2013reionization, battaglia2013reionization3, alvarez2016kinetic, chen2022amberpksz}.

The kSZ signal has now been detected statistically through pairwise momentum estimators and related techniques applied to CMB data from {\it Planck}, ACT and SPT in combination with galaxy surveys \citep{hand2012evidence, CHM2015, Planckunbound2016, schaan2016evidence, soergel2016detection, bernardis2017detection, Planckdispersion2018, Li2018, calafut2021atacama}, and through stacking of individual galaxy clusters using the sign of their reconstructed line-of-sight velocity \citep{tanimura2021direct, tanimura2022convolutional}. Small-scale CMB measurements have further established the total kSZ power at $\ell \sim 3000$ at the few-$\mu\mathrm{K}^2$ level. Using South Pole Telescope data \citep{carlstrom201110, reichardt2012measurement}, \citet{reichardt2021improved} report a detection of the combined homogeneous and patchy kSZ signal with amplitude $D_{3000}^{\mathrm{kSZ}} = 3.0 \pm 1.0\,\mu\mathrm{K}^2$, representing the first $\geq 3\sigma$ detection of the total kSZ contribution. When interpreted using model templates that separate post-reionization and EoR components, this measurement implies a patchy kSZ amplitude of $D_{3000}^{\mathrm{pkSZ}} = 1.1^{+1.0}_{-0.7}\,\mu\mathrm{K}^2$ ($1\sigma$) when combined with the thermal SZ bispectrum. The corresponding upper bound on the duration of reionization is $\Delta z_{\mathrm{re}} < 4.1$ at $2\sigma$, with dependence on the assumed homogeneous kSZ contribution. The SPT-3G D1 release reports $D_{3000}^{\mathrm{kSZ}} = 1.98 \pm 0.87\,\mu\mathrm{K}^2$, which gives a $2\sigma$ upper limit on the duration of reionization of $\Delta^{50}z_{\mathrm{re}} < 4.2$ for a semi-analytic model, or an upper limit of $\Delta^{90}z_{\mathrm{re}} < 7.0$ for the AMBER simulations \citep{chaubal2026spt3g}. Analyses of the Atacama Cosmology Telescope data yield consistent constraints, placing an upper limit of $D_{3000}^{\mathrm{kSZ}} < 3.7\,\mu\mathrm{K}^2$ at $2\sigma$ in combination with \textit{Planck} \citep{louis2025atacama}. More recently, \citet{beringue2025atacama} limited the duration of reionization to $\Delta z_{\mathrm{re}} < 4.4$ at $2\sigma$ from the ACT kSZ power, assuming that the late-time kSZ contributes no power. Future high-resolution, low-noise CMB experiments, including the Simons Observatory \citep{ade2019simons, abitbol2025simons} and SPO \citep{anderson2022spt}, are expected to substantially improve sensitivity to the patchy kSZ signal and enable more precise constraints on the reionization history.

Measurements of the kSZ and \tcm power spectra already provide significant constraints on reionization. \citet{nikolic2023inferring} showed that a single patchy kSZ data point at $\ell = 3000$, when interpreted with forward modeling based on \textsc{21cmFAST} \citep{mesinger201121cmfast, murray202021cmfast}, yields meaningful constraints on the timing and duration of reionization. Using the same $\ell = 3000$ kSZ measurement, \citet{georgiev2024constraining} demonstrated that combining the kSZ datapoint and two \tcm power spectrum measurements at different redshifts substantially tightens the constraints on the EoR. This highlights the strong complementarity of the two probes and shows that even in the early stages of \tcm detections, joint analyses can significantly reduce degeneracies and improve constraints on the duration and topology of reionization.

The shared information between the CMB and the \tcm background is inaccessible when the two datasets are analysed independently. Cross-correlation analyses offer a powerful means of isolating cosmological signals of interest, enhancing robustness by suppressing uncorrelated noise and systematics. Furthermore, cross-correlations allow detection even when individual probes are swamped by systematics and foreground residuals. Motivated by this, cross-correlations between the kSZ effect and the \tcm signal have been explored both analytically and numerically \citep{alvarez2006cosmic, jelic2010cross, tashiro2011second,alvarez2016kinetic}, though these approaches are limited by line-of-sight velocity cancellations that suppress the kSZ signal in direct correlations. A widely adopted solution filters the CMB temperature map and squares the result to remove sign cancellations in the kSZ field \citep{dore2004beyond, ferraro2016kinematic, hill2016kinematic}, enabling cross-correlation with EoR tracers such as the \tcm field \citep{ma2018measuring, la202021, la2022prospects}, but at the cost of discarding velocity sign and phase information. Also, foreground contamination in \tcm observations primarily affects large-scale line-of-sight modes, which are also the modes most relevant for the kSZ signal. To mitigate this loss of information, recent work has proposed squaring the \tcm field to recover information on these suppressed modes \citep{zhou2025prospects}, at the expense of increased noise. An alternative line of work uses quadratic estimators to statistically reconstruct the large-scale velocity (dipole) field from cross-correlations between \tcm and kSZ maps \citep{hotinli2022reconstructing}. This reconstructed dipole field can then be cross-correlated with reionization tracers to constrain the EoR.

Rather than relying on cross-correlations of squared maps, or on quadratic-estimator reconstructions of the dipole field, we reconstruct the large-scale line-of-sight velocity field directly from the \tcm brightness temperature using linear perturbation theory. The rationale behind this is that the peculiar velocity $\mathbf{v}$ at any point $\mathbf{r}$ is determined by an integral over the entire density field,        $\mathbf{v}(\mathbf{r}) \propto \int                              \delta(\mathbf{r}')\,\frac{\mathbf{r}' - \mathbf{r}}{|\mathbf{r}' -
  \mathbf{r}|^3}\,\mathrm{d}^3\mathbf{r}'$,                                                                         
a non-local structure with two useful consequences for our    reconstruction. First, the velocity probed by the kSZ effect is set by  
the same density field that the \tcm signal traces. Second, the integral
gives the velocity a coherence length much larger than the typical scale of ionized regions during most of reionization.
Since the kSZ temperature fluctuation is proportional to the electron momentum density, preserving the velocity sign is essential for a physically-interpretable, first-order correlation. Our approach retains this directional information, enabling the construction of a redshift-dependent kSZ signal. Applying this framework to numerical simulations of the EoR, we cross-correlate the resulting velocity-reconstructed kSZ signal with the true patchy kSZ signal of the same redshift. Because the \tcm field transitions from tracing the matter density to being dominated by ionization fluctuations as reionization progresses, the cross-correlation changes sign at a redshift that is directly tied to the timing and morphology of reionization. We show that this first-order cross-correlator, for noise-free simulations, is sensitive to differences between EoR models.

In Section~\ref{sec:simulations}, we describe the simulation framework used to model the EoR and generate the corresponding \tcm and kSZ maps. Section~\ref{sec:method} outlines the velocity reconstruction and the construction of the reconstructed kSZ signal. In Section~\ref{sec:results}, we present our results, followed by a discussion and conclusion in Section~\ref{sec:disc_conc}.

\section{Simulating the EoR and its signals}
\label{sec:simulations}

To test our linear-reconstruction assumption and explore its performance in the cross-correlation analysis, we first require simulated \tcm fields and kSZ maps from the EoR. In this section, we describe the simulations used in this work and outline the procedures for constructing the corresponding \tcm and kSZ signals.

\subsection{Simulation}
\label{subsec:simulation}

For our numerical analysis, we use simulations produced with \textsc{grizzly} \citep{ghara201521}, a semi-numerical radiative transfer code specifically designed to model the EoR. \textsc{grizzly} utilizes a 1D radiative transfer scheme and follows the \textsc{bears} algorithm with modifications \citep{thomas2009fast}. This methodology, which avoids solving full 3D radiative transfer equations by using pre-generated 1D ionization profiles and assuming isolated ionized regions are perfectly spherical, achieves a significant computational advantage compared to full 3D codes like \textsc{C2-RAY} \citep{mellema2006c2, hirling2023pyc2ray}. Instead of tracking the sequential evolution of the IGM state, \textsc{grizzly} calculates the IGM state from scratch at every output redshift, capturing time evolution by following the growth history of dark matter haloes to determine their effective mass. Comparisons show that \textsc{grizzly} produces ionization maps and 21\,cm signal outputs that are highly comparable to accurate 3D simulations, with the power spectrum of the brightness temperature fluctuation typically agreeing within $\sim 10$ per cent throughout the entire reionization history \citep{Ghara2018}. This level of agreement is consistent with the typical spread found across different semi-numerical and numerical reionization codes \citep{zahn2011comparison, majumdar2014use}, and is well within the expected observational uncertainties of current and upcoming 21\,cm experiments.

The simulation adopts a flat $\Lambda$CDM cosmology with parameters consistent with the WMAP 9-year results \citep{hinshaw2013nine}: $h = 0.7$, $\Omega_{\rm m} = 0.27$, $\Omega_\Lambda = 0.73$, and $\Omega_{\rm b} = 0.044$, and spans a comoving volume of $500\,\mpch$ with a grid resolution of $600^3$ cells, corresponding to a spatial resolution of approximately $0.83\,\mpch$ per cell. The simulation provides realizations of the matter overdensity $\delta(\mathbf{x},z)$, the neutral hydrogen fraction $x_{\mathrm{HI}}(\mathbf{x},z)$, and the peculiar velocity field $\mathbf{v}(\mathbf{x},z)$ across 51 redshift slices during the EoR, providing all the constituents required for our analysis. The adopted cosmological parameters and astrophysical source model are described in Appendix~\ref{app:source_model}.

To assess the sensitivity of our results to the reionization history, we additionally use \textsc{21cmFAST} \citep{mesinger201121cmfast, murray202021cmfast} to generate alternative EoR models. Its semi-numerical approach and computational efficiency make it well-suited for exploring multiple reionization scenarios. We adopt a box of $500\,\mathrm{Mpc}$ (comoving) with a $600^3$ initial-conditions grid and a $300^3$ ionization grid. Appendix~\ref{app:model_dependence} describes the different models.

\subsection{The kSZ signal}
\label{subsec:ksz_theory}

The kSZ effect \citep{sunyaev1980velocity} arises when CMB photons Thomson scatter off free electrons that have a coherent bulk velocity along the line of sight, resulting in a Doppler shift in the photon energy. In contrast to the thermal Sunyaev--Zel'dovich (tSZ) effect, which is sourced by the random thermal motions of hot electrons and distorts the CMB spectrum, the kSZ effect preserves the blackbody shape and is therefore frequency independent. This makes it observationally degenerate with the primary CMB anisotropies and harder to isolate. The relative temperature fluctuation observed in the direction $\nhat$ can be written as an integral over redshift,
\begin{equation}
\label{eq:ksz_redshift_integral}
\frac{\Delta T_{\text{kSZ}}}{\overline{T}_{\text{CMB}}}(\nhat)
= -\sigma_{\rm T} \int_{z_0}^{z_t} \mathrm{d}z\,\frac{\mathrm{d}t}{\mathrm{d}z}\,
  e^{-\tau_{\rm e}(z)}\, n_{\rm e}(\mathbf{x},z)\,
  \mathbf{v}(\mathbf{x},z)\cdot\nhat,
\end{equation}
where $n_{\rm e}$ is the free electron number density, $\sigma_{\rm T}$ the Thomson cross section, and $\mathbf{v}\cdot\hat{\mathbf{n}}$ the line-of-sight component of the peculiar velocity. In our simulations, the line of sight is taken along the $z$-axis of the simulation box, so for the rest of this work $\mathbf{v}\cdot\hat{\mathbf{n}} = v_z$. The integration runs from a low-redshift bound $z_0$ back to a higher redshift $z_t$, set above the start of reionization where the kSZ contribution becomes negligible \citep{mesinger2012kinetic, iliev2007kinetic} (see right panel of Fig.~\ref{fig:cross_correlator_evolution}). In this work the bounds are set by the lowest ($z_0 = 6.06$) and highest ($z_t = 12.05$) snapshots of our coeval-box simulations, so the simulated kSZ map contains only the patchy contribution. The post-reionization homogeneous kSZ at $z<6$ that adds to the full observed signal is not modeled here. It arises at lower redshift than the reconstructed signal and is therefore largely uncorrelated with it, so it adds variance to a cross-correlation with the observed map but little signal. The Thomson optical depth is
\begin{equation}
\label{eq:optical_depth}
\tau_{\rm e}(z) = \sigma_{\rm T} \int_0^z \mathrm{d}z'\, c\,\frac{\mathrm{d}t}{\mathrm{d}z'}\, n_{\rm e}(z'),
\end{equation}
such that $e^{-\tau_{\rm e}(z)}$ is the probability that a photon scattered at $z$ reaches the observer without further scattering. Over the redshift range relevant for the kSZ contribution the optical depth is small, so $e^{-\tau_{\rm e}(z)}\approx 1$ to good approximation \citep{aghanim2020planck}.

Equation~\eqref{eq:ksz_redshift_integral} shows that the kSZ signal is proportional to the line-of-sight component of the electron momentum density $n_{\rm e}\,\mathbf{v}$. If the free electron distribution were perfectly homogeneous, contributions from large-scale velocity flows would cancel along each line of sight and the net kSZ anisotropy would be strongly suppressed \citep{kaiser1984minimal}. In practice, spatial fluctuations in the electron density weight some portions of the velocity field more strongly than others and prevent exact cancellation.

We decompose the electron density in terms of fluctuations in the baryon density and ionized fraction. Let $x_{\rm e}$ be the ionized fraction and $n_{\rm b}$ the baryon number density, with perturbations $\delta_{x_{\rm e}} = x_{\rm e}/\bar{x}_{\rm e} - 1$ and $\delta_{\rm b} = n_{\rm b}/\bar{n}_{\rm b} - 1$. The velocity fluctuations are retained at first order in $\mathbf{q}$. Higher-order velocity terms (and cross-terms) are negligible on the scales relevant for the patchy kSZ signal targeted here \citep{ostriker1986ov}. Expanding to first order (neglecting the second-order term $\delta_{\rm b}\delta_{x_{\rm e}}$) and substituting into Equation~\eqref{eq:ksz_redshift_integral} gives
\begin{align}
\frac{\Delta T_{\text{kSZ}}}{\overline{T}_{\text{CMB}}}(\hat{\mathbf{n}})
&= -\,\sigma_{\rm T}
\int_{z_0}^{z_t} \mathrm{d}z\,
\frac{\mathrm{d}t}{\mathrm{d}z}\,
e^{-\tau_{\rm e}(z)}\,
\bar{x}_{\rm e}\bar{n}_{\rm b}\,
(\mathbf{q}\cdot \mathbf{\hat{n}}), \nonumber \\
&\text{with} \quad
\mathbf{q} = (1+\delta_{x_{\rm e}}+\delta_{\rm b})\mathbf{v}.
\label{eq:ksz_eq4}
\end{align}

In simulations, this integral is evaluated as a discrete sum over voxels along the line of sight, with each voxel weighted by its differential Thomson optical depth $\Delta\tau \equiv (\mathrm{d}\tau/\mathrm{d}z)\,\Delta z$ times the local line-of-sight momentum density.

At late times, after reionization, $\delta_{x_{\rm e}}$ is small, and the kSZ signal is sourced mainly by baryon density perturbations $\delta_{\rm b}$. During the EoR, $\delta_{x_{\rm e}}$ becomes large and highly non-Gaussian as ionized bubbles grow and overlap, so that inhomogeneities in the ionization field dominate the kSZ signal. Given the interest in cross-correlating the kSZ signal with \tcm fluctuations, this patchy kSZ contribution is the focus of this work.

\subsection{The 21-cm signal}
\label{subsec:21cm_theory}

The differential \tcm brightness temperature of neutral hydrogen relative to the CMB provides a direct probe of the ionization, density, and velocity structure of the intergalactic medium during the Epoch of Reionization. The signal can be expressed as \citep{Furlanetto2006, Pritchard:2011xb}:
\begin{align}
\delta T_{\rm b}(\mathbf{x},z) \approx\; & 27\,\mathrm{mK} \; x_{\mathrm{HI}}(\mathbf{x},z)\left[1+\delta_{\rm b}(\mathbf{x},z)\right] \nonumber \\
& \times \left(1 - \frac{T_{\mathrm{CMB}}(z)}{T_{\rm s}(\mathbf{x},z)}\right)
\left(\frac{1+z}{10}\right)^{\!1/2}
\left(\frac{\Omega_{\rm b} h^2}{0.023}\right) \nonumber \\
& \times \left(\frac{0.15}{\Omega_{\rm m} h^2}\right)^{\!1/2}
\left[\frac{H(z)/(1+z)}{\mathrm{d}v_\parallel(\mathbf{x},z)/\mathrm{d}r_\parallel}\right].
\label{eq:Tb_full}
\end{align}

This expression accounts for the neutral fraction $x_{\mathrm{HI}} = 1 - x_{\rm e}$, the local baryon overdensity $\delta_{\rm b}$, the spin temperature $T_{\rm s}$, and the redshift-space distortion term from the velocity gradient along the line of sight $\mathrm{d}v_\parallel/\mathrm{d}r_\parallel$.

Throughout most of the EoR, the spin temperature is well coupled to the kinetic temperature of the gas and satisfies $T_{\rm s} \gg T_{\mathrm{CMB}}$, such that the temperature coupling term becomes $(1 - T_{\mathrm{CMB}} / T_{\rm s}) \approx 1$. Under this assumption, we adopt the simplified form:
\begin{equation}
\delta T_{\rm b}(\mathbf{x},z) \approx \bar{T}_0(z)\;
x_{\mathrm{HI}}(\mathbf{x},z)\left[1+\delta_{\rm b}(\mathbf{x},z)\right]
\left[\frac{H(z)/(1+z)}{\mathrm{d}v_{\parallel}(\mathbf{x},z)/\mathrm{d}r_{\parallel}}\right],
\label{eq:Tb_simplified}
\end{equation}
where $\bar{T}_0(z)$ absorbs the redshift-dependent prefactors. This form highlights the three primary fluctuating quantities of interest: the neutral fraction, the density field, and the velocity gradient along the line of sight. We use Equation~\eqref{eq:Tb_simplified} as the input to our velocity reconstruction framework, since it isolates the spatially varying components relevant for sourcing the kSZ signal. The prefactor $\bar{T}_0(z)$ is treated as a spatially averaged background that does not affect spatial correlations. With the simulated density, ionization, and velocity fields, together with the corresponding 21\,cm and kSZ signals, we now turn to the question of how to extract velocity information directly from the 21\,cm brightness temperature and use it to reconstruct the patchy kSZ signal.

\begin{figure}
    \centering
    \includegraphics[width=\columnwidth]{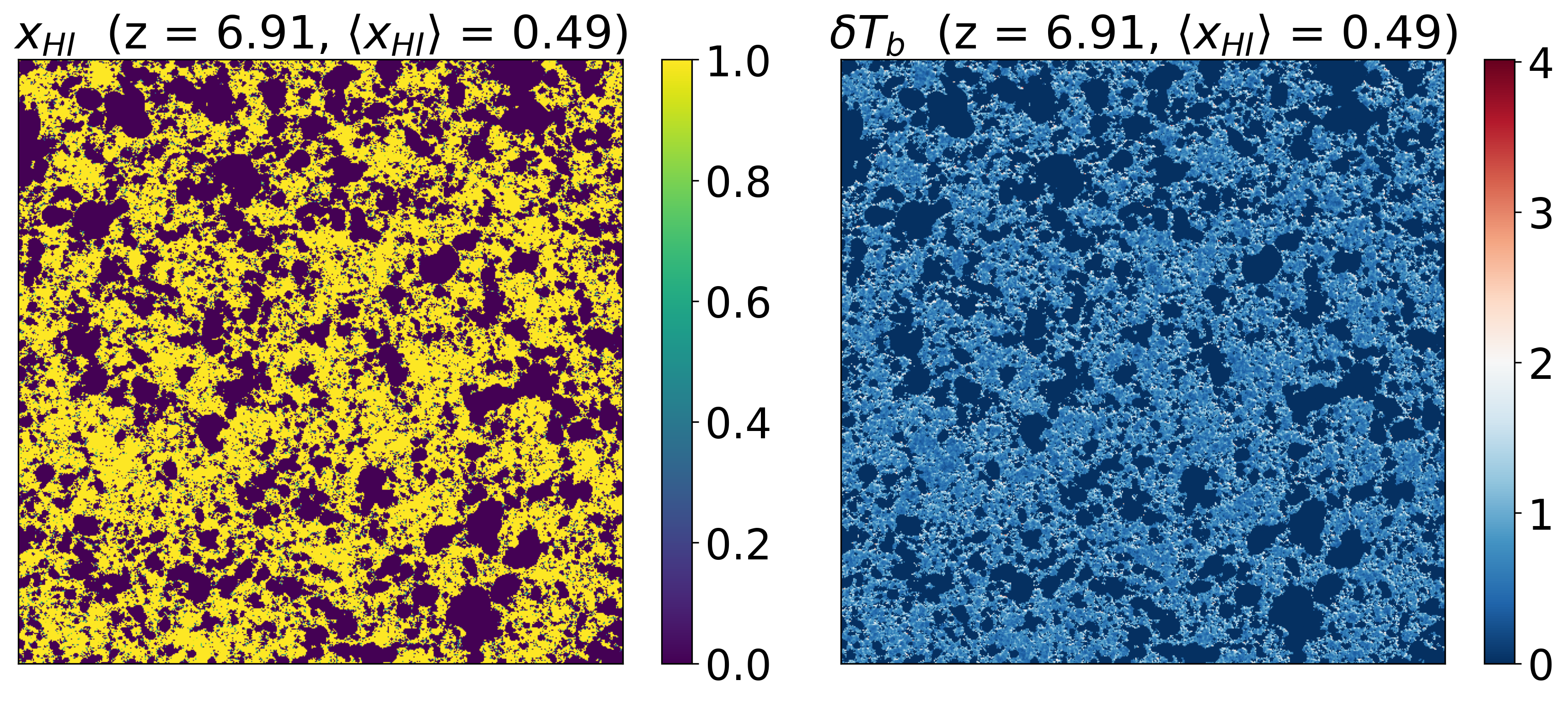}
    \caption{Slices through the simulation volume at the midpoint of reionization, showing the neutral hydrogen fraction $x_{\mathrm{HI}}$ (left) and the corresponding \tcm brightness temperature $\delta T_{\rm b}$ (right). The spatial correspondence between ionized regions and the \tcm signal illustrates how the brightness temperature traces the neutral gas distribution during the EoR.}
    \label{fig:sim_slice}
\end{figure}

Fig.~\ref{fig:sim_slice} shows slices through the simulation volume at the midpoint of reionization, illustrating the spatial correspondence between the neutral fraction and the \tcm brightness temperature.

\section{Method}
\label{sec:method}

Cross-correlations between projected \tcm maps and the kSZ signal have been studied extensively \citep{dore2004beyond, alvarez2006cosmic, jelic2010cross, alvarez2016kinetic, ma2018measuring, la202021}. A recent approach proposed squaring both fields to suppress cancellations arising from the sign of the line-of-sight velocity and to mitigate the loss of large-scale modes in \tcm observations due to foreground contamination \citep{zhou2025prospects}. In this work, we pursue a complementary strategy in which we first reconstruct the large-scale velocity field directly from the three-dimensional \tcm signal, and subsequently use this reconstructed velocity field to construct a redshift-dependent reconstructed kSZ signal. This signal is then cross-correlated with the simulated kSZ map.

By reconstructing the velocity field itself, this approach avoids the cancellations arising from the sign of the line-of-sight velocity that motivate the use of squared kSZ and \tcm maps. \citet{hotinli2022reconstructing} developed a quadratic estimator for the large-scale dipole (velocity) field by cross-correlating redshifted \tcm brightness temperature fluctuations and small-scale CMB temperature anisotropies from the kSZ effect. Their technique recovers the velocity field statistically, from the coupling between small-scale \tcm and CMB modes. In this work, we aim to reconstruct the large-scale line-of-sight velocity field directly from \tcm brightness temperature maps, using a linear perturbation theory relation between velocity and density. Unlike approaches based on higher-order statistics or mode coupling, our method operates at the field level, preserving the velocity sign and enabling physically interpretable, first-order correlations with the kSZ signal. This section outlines the procedure used to extract the velocity field and construct the corresponding kSZ signal from the simulated \tcm data.

\subsection{Linear velocity--density relation}
\label{subsec:vel_reconstruction_theory}

On sufficiently large scales, the evolution of density and velocity perturbations is accurately described by the linearized Newtonian fluid equations \citep[see e.g.][Chapter 8]{dodelson2020modern}. The peculiar velocity field is sourced by gradients in the total matter overdensity $\delta_{\rm m}$. For a pressureless fluid evolving in an expanding background, the continuity equation reads
\begin{equation}
\label{eq:density_to_velocity}
\dot{\delta}_{\rm m} + \frac{1}{a}\,\nabla\cdot\mathbf{v} = 0,
\end{equation}
where $a$ is the scale factor and $\mathbf{v}$ denotes the peculiar velocity field. Transforming to Fourier space, $\nabla \rightarrow i\mathbf{k}$, this equation becomes
\begin{equation}
\dot{\delta}_{{\rm m},\mathbf{k}} + \frac{i}{a}\,\mathbf{k}\cdot\mathbf{v}_{\mathbf{k}} = 0.
\end{equation}
On cosmological scales, the velocity field is expected to be irrotational, such that $\mathbf{v}_{\mathbf{k}}$ is parallel to $\mathbf{k}$. Solving for the velocity field then yields
\begin{equation}
\mathbf{v}_{\mathbf{k}} = i\,a\,\frac{\mathbf{k}}{k^{2}}\,\dot{\delta}_{{\rm m},\mathbf{k}}.
\end{equation}

Assuming linear growth of density perturbations, $\delta_{\rm m}(\mathbf{k},t)=D(t)\,\delta_{\rm m}(\mathbf{k},t_0)$, and defining the linear growth rate as
\begin{equation}
f \equiv \frac{\mathrm{d}\ln D}{\mathrm{d}\ln a},
\end{equation}
we obtain $\dot{\delta}_{{\rm m},\mathbf{k}} = H f \delta_{{\rm m},\mathbf{k}}$. Substituting this into the expression above leads to the linear velocity--density relation,
\begin{equation}
\label{eq:vel_to_density}
\mathbf{v}_{\mathbf{k}} = i\,a\,H\,f\,\frac{\mathbf{k}}{k^{2}}\,\delta_{{\rm m},\mathbf{k}}.
\end{equation}

This relation highlights that the peculiar velocity field is dominated by long-wavelength density fluctuations due to the $k^{-1}$ weighting. On the linear scales relevant for our analysis, baryon perturbations closely track the total matter, $\delta_{\rm b} \approx \delta_{\rm m}$ \citep{eisenstein1998baryonic}. Reconstructing the velocity field therefore requires a tracer of the baryon density field. During the EoR, the \tcm brightness temperature of neutral hydrogen is the most promising tracer of baryon fluctuations at these redshifts.

\subsubsection{21-cm velocity reconstruction}
\label{subsec:21cm_vel_reconstruction}

Starting from Equation~\eqref{eq:Tb_simplified}, the \tcm signal depends on fluctuations in the neutral fraction, baryon density, and the line-of-sight velocity gradient. To analytically isolate the dominant contributions relevant for large-scale velocity reconstruction, we first omit the redshift-space distortion term and treat the \tcm field as a tracer of the density and ionization structure, which dominate on the scales of interest. We also omit this term in the numerical analysis. In linear theory it adds $f\mu^2$ to the factor $(1+R)$ of Equation~\eqref{eq:vrec_bias_ratio}, with $\mu$ the cosine of the angle between $\mathbf{k}$ and the line of sight, which moves the sign change described below to lower neutral fractions, from $\langle x_{\mathrm{HI}}\rangle \approx 0.85$ to $0.78$ in our simulation. To demonstrate analytically which terms dominate the reconstruction, we use the approximation,
\begin{equation}
\delta T_{\rm b}(\mathbf{x},z)
\approx
\bar{T}_0(z)\,
x_{\mathrm{HI}}(\mathbf{x},z)\,
\bigl(1+\delta_{\rm b}(\mathbf{x},z)\bigr).
\end{equation}
Here $\bar{T}_0(z)$ denotes the redshift-dependent prefactor introduced in Section~\ref{subsec:21cm_theory}. The spatial mean brightness temperature is
\begin{equation}
\langle \delta T_{\rm b} \rangle(z)
=
\bar{T}_0(z)\,\bar{x}_{\mathrm{HI}}(z).
\end{equation}

To connect the observable to the linear velocity--density relation in Equation~\eqref{eq:vel_to_density}, we require a dimensionless fluctuation field. We therefore define the fractional \tcm fluctuation field as
\begin{equation}
\delta_{21}(\mathbf{x},z)
\equiv
\frac{\delta T_{\rm b}(\mathbf{x},z)}
{\langle \delta T_{\rm b} \rangle(z)}
- 1 .
\end{equation}

Writing the neutral fraction as
\begin{equation}
x_{\mathrm{HI}}(\mathbf{x},z)
=
\bar{x}_{\mathrm{HI}}(z)
+
\delta x_{\mathrm{HI}}(\mathbf{x},z)
=
\bar{x}_{\mathrm{HI}}(z)
\left(1+\frac{\delta x_{\mathrm{HI}}(\mathbf{x},z)}
{\bar{x}_{\mathrm{HI}}(z)}\right),
\end{equation}
and linearizing to first order in fluctuations (neglecting higher-order terms) yields
\begin{equation}
\delta_{21}(\mathbf{x},z)
\approx
\delta_{\rm b}(\mathbf{x},z)
+
\frac{\delta x_{\mathrm{HI}}(\mathbf{x},z)}
{\bar{x}_{\mathrm{HI}}(z)}.
\label{eq:delta21_linear_main}
\end{equation}

While $\delta x_{\mathrm{HI}}/\bar{x}_{\mathrm{HI}}$ is no longer a small perturbation at intermediate neutral fractions, the higher-order terms involving $\delta x_{\mathrm{HI}}$ are neglected here purely to present the underlying physical mechanism analytically; the reconstruction itself is carried out numerically on the simulation maps and retains the full nonlinearity. 

On sufficiently large scales, ionization fluctuations correlate with the underlying matter density field. We therefore introduce the ratio
\begin{equation}
R(\mathbf{x},z)
\equiv
\frac{\delta x_{\mathrm{HI}}(\mathbf{x},z)}
{\bar{x}_{\mathrm{HI}}(z)\,\delta_{\rm b}(\mathbf{x},z)} ,
\end{equation}
which allows Equation~\eqref{eq:delta21_linear_main} to be written as
\begin{equation}
\delta_{21}(\mathbf{x},z)
\approx
\bigl[1 + R(\mathbf{x},z)\bigr]\,
\delta_{\rm b}(\mathbf{x},z).
\end{equation}

Assuming linear theory to hold on the scales of interest, we now express this relation in Fourier space, where the velocity--density relation applies independently to each mode. Defining
\begin{equation}
R(k,z)
\equiv
\frac{\delta x_{\mathrm{HI}}(k,z)}
{\bar{x}_{\mathrm{HI}}(z)\,\delta_{\rm b}(k,z)},
\end{equation}
we obtain
\begin{equation}
\delta_{21}(k,z)
=
\bigl[1 + R(k,z)\bigr]\,
\delta_{\rm b}(k,z).
\label{eq:delta21_bias_main}
\end{equation}

Substituting Equation~\eqref{eq:delta21_bias_main} into the linear velocity--density relation of Equation~\eqref{eq:vel_to_density}, and using $\delta_{\rm b} \approx \delta_{\rm m}$ on the scales of interest, gives the 21-cm-derived velocity field
\begin{equation}
\mathbf{v}_{21}(\mathbf{k},z)
\equiv
i\,aHf\,
\frac{\mathbf{k}}{k^{2}}\,
\delta_{21}(\mathbf{k},z)
\approx
\bigl[1+R(k,z)\bigr]\,
\mathbf{v}(\mathbf{k},z).
\label{eq:vrec_bias_ratio}
\end{equation}
We denote this field $\mathbf{v}_{21}$ to emphasize that it is a 21-cm-based estimator and re-emphasize that the relation in Equation~\eqref{eq:vrec_bias_ratio} is an analytical approximation only. The reconstruction is performed numerically on the simulation maps and retains the full nonlinearity.

The quantity $R(k,z)$ encodes the evolving competition between density and ionization fluctuations during reionization. We measure $R(k,z)$ directly from the simulations and present the results in Appendix~\ref{app:R_measurement}. At early times, when the neutral fraction is nearly uniform, $\delta x_{\mathrm{HI}}$ is small and $R \approx 0$, so $\delta_{21}$ traces the matter overdensity with the same sign. As reionization progresses, overdense regions ionize first, implying $\delta x_{\mathrm{HI}} < 0$ in overdense environments and therefore $R<0$. When $|R| > 1$, the factor $(1+R)$ becomes negative, and the \tcm field becomes anti-correlated with the underlying density field.

\begin{figure*}
  \centering
  \includegraphics[width=0.85\textwidth]{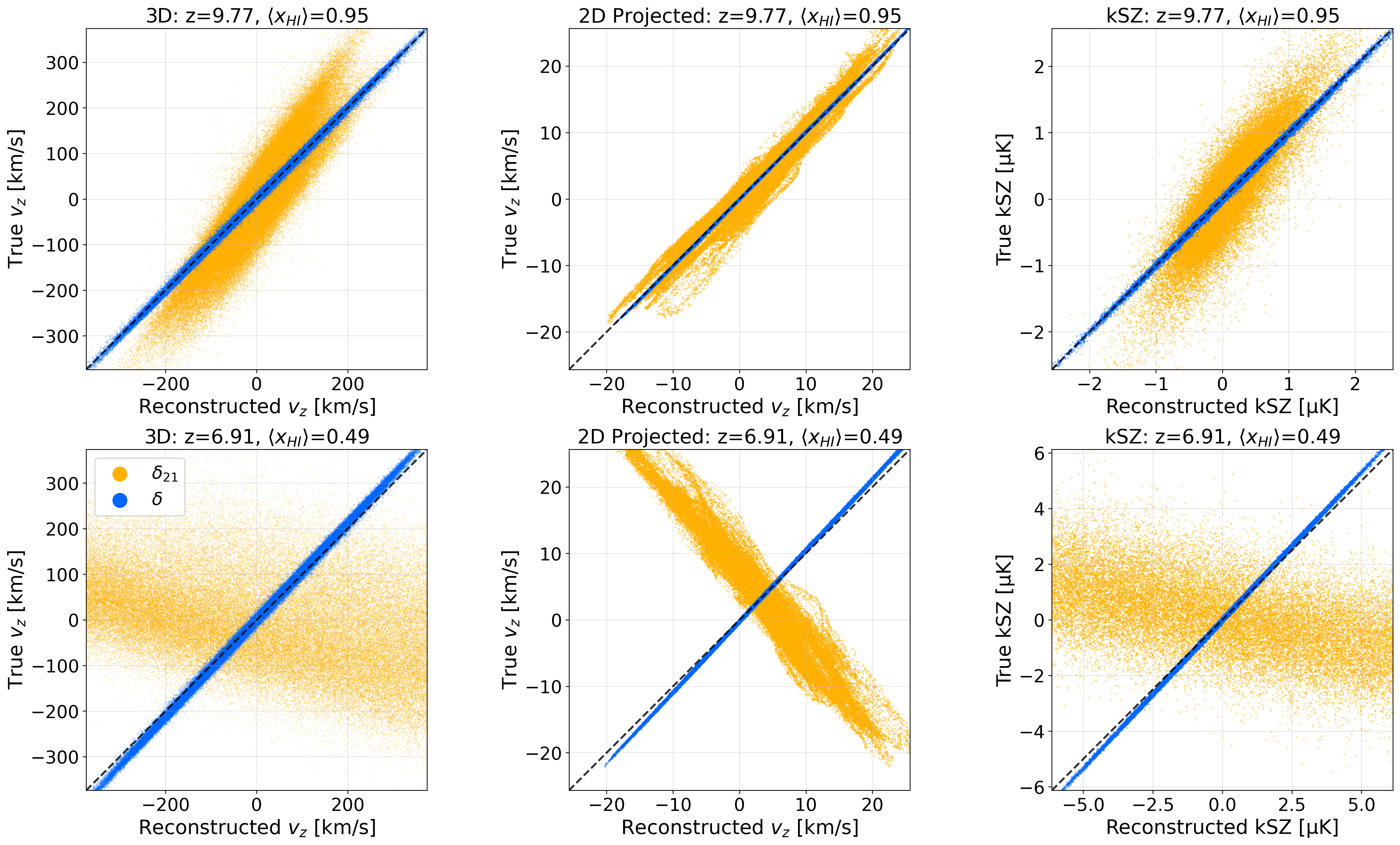}
  \caption{Voxel-by-voxel comparison between the linear-theory-reconstructed and true fields at two stages of reionization. \textit{Left column}: three-dimensional reconstructed line-of-sight velocity $v_z$. \textit{Middle column}: line-of-sight-projected velocity. \textit{Right column}: reconstructed versus true kSZ signal. \textit{Top row}: an early stage of reionization ($z=9.77$, $\langle x_{\mathrm{HI}}\rangle=0.95$). \textit{Bottom row}: a later stage ($z=6.91$, $\langle x_{\mathrm{HI}}\rangle=0.49$). Both blue and orange points are obtained via the linear continuity relation but using different inputs: blue uses the true matter overdensity $\delta_{\rm m}$ directly, while orange uses $\delta_{21}$ and differs from the former by the factor $(1+R(k,z))$; this is the $\mathbf{v}_{21}$ defined in Equation~\eqref{eq:vrec_bias_ratio}. The right column shows how this propagates to the patchy kSZ signal.}
  \label{fig:velocity_scatter}
\end{figure*}

Fig.~\ref{fig:velocity_scatter} shows this behaviour for both the three-dimensional and projected fields. Throughout this work, \textit{projection} refers to integrating the line-of-sight component of the velocity field along the simulation $z$-axis, producing a 2D field on the transverse plane. At the beginning of the EoR ($z=9.77$, $\langle x_{\mathrm{HI}}\rangle=0.95$), the \tcm signal closely follows the underlying matter overdensity, and the reconstructed velocity (orange) traces the true velocity (blue). By the midpoint of reionization ($z=6.91$, $\langle x_{\mathrm{HI}}\rangle=0.49$), fluctuations in the ionization field start to dominate. In this regime, the \tcm brightness temperature no longer simply traces the matter distribution; instead, ionized regions preferentially form in overdensities, inverting the relation between the \tcm field and the underlying density field on the relevant scales. This manifests as a rotation and broadening of the scatter distribution, reflecting the changing proportionality factor $(1+R)$. 

The 3D scatter is dominated by small-scale stochastic fluctuations that average out upon line-of-sight projection. The middle column of Fig.~\ref{fig:velocity_scatter} shows the corresponding 2D projection, with a clearer and less scattered correlation trend. This projected velocity field is the quantity relevant for the kSZ signal, which is sourced by coherent large-scale velocity modes. We present the full evolution of the cross-correlator across the EoR in Section~\ref{sec:results}.

\subsection{Patchy kSZ reconstruction}
\label{subsec:ksz_reconstruction}

\begin{figure}
    \centering
    \includegraphics[width=\columnwidth]{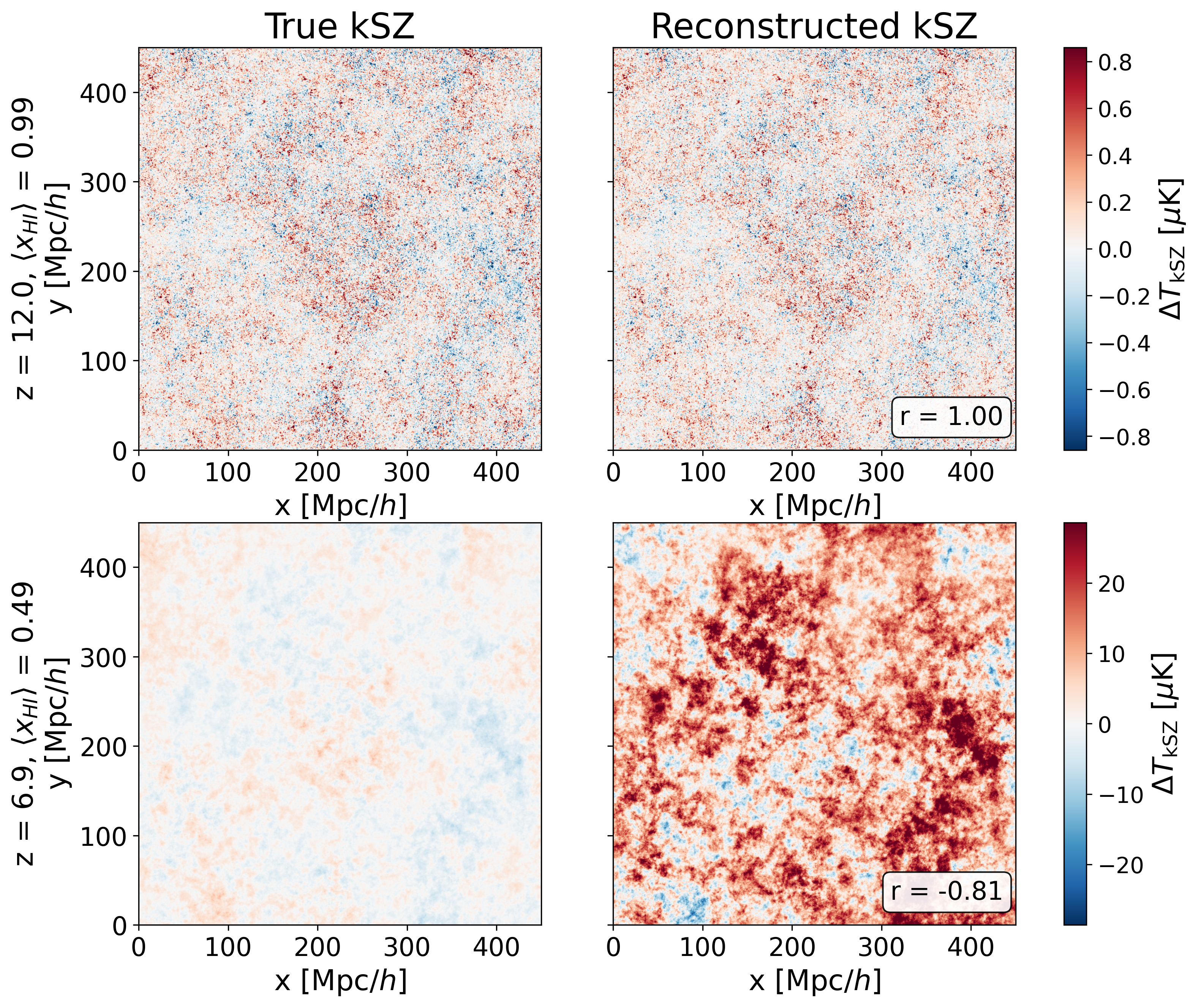}
    \caption{True (left) and reconstructed (right) kSZ maps at two stages of reionization. Top: $z=12.0$, $\langle x_{\mathrm{HI}} \rangle = 0.99$, where the reconstruction closely matches the true signal ($r=1.00$). Bottom: $z=6.9$, $\langle x_{\mathrm{HI}} \rangle = 0.49$, where the maps are strongly anti-correlated ($r=-0.81$), reflecting the sign reversal of the reconstructed velocity when ionization fluctuations dominate.}
    \label{fig:ksz_per_redshift}
\end{figure}

After reconstructing the line-of-sight velocity field from the \tcm signal, we construct a corresponding reconstructed redshift-dependent kSZ signal. The kSZ temperature fluctuation along a given line of sight is given by Equation~\eqref{eq:ksz_eq4}. In the simulations, the integral is evaluated as a discrete summation over voxels along the line of sight through the simulation volume. We perform this calculation using both the true simulated velocity field, producing a simulated kSZ map, and the reconstructed velocity field, producing a reconstructed kSZ map. Both maps use the simulated electron density, so they differ only in the velocity.

In a fully realistic setting, an accurate reconstruction of the kSZ signal would require knowledge of the electron density, and hence of both the matter density and ionization fields. The present analysis therefore does not aim to provide a complete kSZ reconstruction. Instead, it serves as a proof of concept designed to isolate the role of the velocity field, which is the primary source of sign cancellations that motivate the use of squared kSZ maps in existing analyses. By focusing on the velocity contribution alone, we test whether large-scale kSZ-relevant velocity information can be recovered from the \tcm signal. This constitutes a necessary first step toward more realistic reconstruction schemes that combine velocity, density, and ionization information, all of which are, in principle, encoded in \tcm observations. \citet{bidenko2024inferring} demonstrated that the ionized fraction and matter density fields can both be inferred from \tcm data with machine-learning methods, providing what is needed for a full electron-momentum kSZ reconstruction. The realistic case, where we reconstruct the electron momentum field, including \tcm noise, foreground filtering, and CMB-side noise, is the focus of a follow-up study.

Fig.~\ref{fig:ksz_per_redshift} illustrates the kSZ reconstruction at two representative stages of the EoR. At early times ($z=12.0$, $\langle x_{\mathrm{HI}} \rangle = 0.99$), the reconstructed map closely matches the true map ($r=1.00$), as the \tcm field traces the underlying density. At intermediate stages ($z=6.9$, $\langle x_{\mathrm{HI}} \rangle = 0.49$), the maps are strongly anti-correlated ($r=-0.81$): the reconstructed kSZ appears as an inverted version of the true signal, reflecting the sign reversal in $(1+R)$ when ionization fluctuations dominate. The right column of Fig.~\ref{fig:velocity_scatter} shows   
  the same behaviour voxel by voxel: at $z=9.77$ the        
  reconstructed and true kSZ track each other closely, while
  at $z=6.91$ they are anti-correlated.

\FloatBarrier

\section{Results}
\label{sec:results}

\subsection{Correlation metrics}
\label{subsec:metrics}

To quantify how well the reconstructed fields recover the simulated fields, we use two complementary measures. The scale-averaged Pearson correlation coefficient between map $Z(\mathbf{x})$ and map $Y(\mathbf{x})$, computed by averaging over voxels in real space, is
\begin{equation}
\label{eq:pearson_r}
r = \frac{\langle (Z(\mathbf{x})-\bar Z)(Y(\mathbf{x})-\bar Y)\rangle}{\sigma_Z \sigma_Y},
\end{equation}
where angle brackets denote an average over voxels and $\sigma$ denotes the standard deviation. The corresponding scale-dependent correlation coefficient, computed in Fourier space from the cross- and auto-power spectra, is
\begin{equation}
\label{eq:r_fourier}
r(k) = \frac{P_{ZY}(k)}{\sqrt{P_{ZZ}(k)\,P_{YY}(k)}},
\end{equation}
where $P_{ZY}(k)$ is the cross-power spectrum between $Z$ and $Y$ and $P_{ZZ}(k)$ and $P_{YY}(k)$ are the corresponding auto-power spectra. A value $r=1$ implies perfect correlation, $r=0$ indicates uncorrelated fields, and $r=-1$ indicates full anti-correlation.

\subsection{Velocity reconstruction}
\label{subsec:vel_results}

\begin{figure*}
    \centering
    \includegraphics[width=\textwidth]{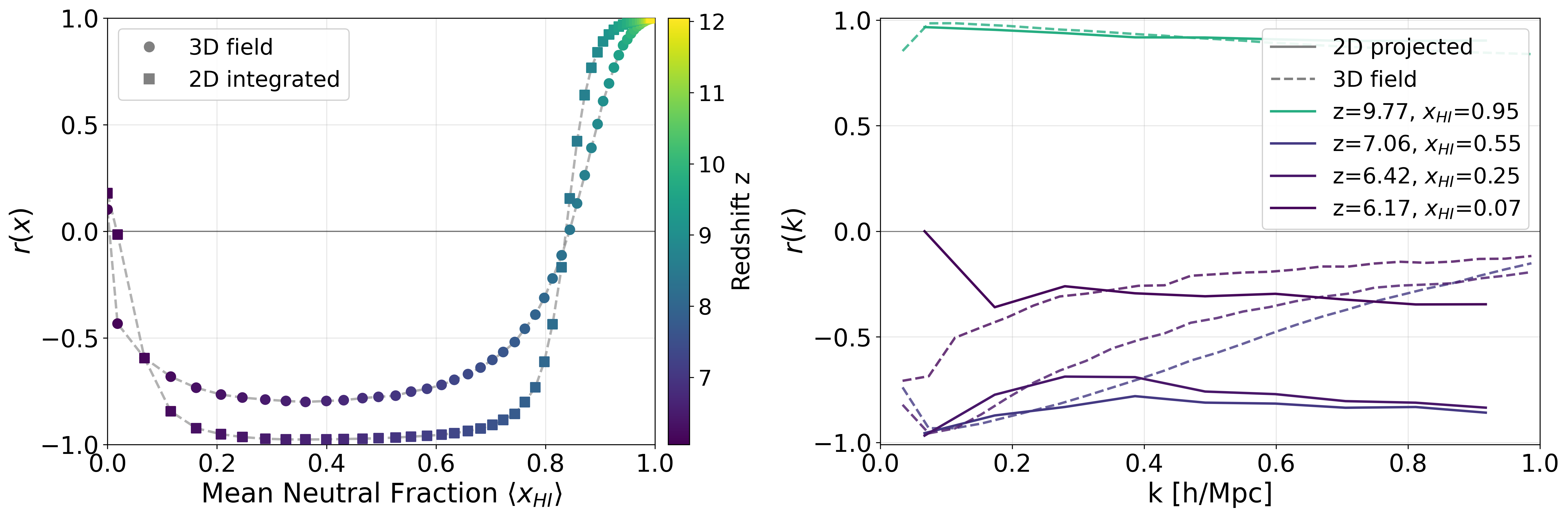}
    \caption{Left: scale-averaged Pearson correlation coefficient between the true and reconstructed line-of-sight velocity as a function of the mean neutral fraction $\langle x_{\rm HI}\rangle$. The circles show the 3D voxel-by-voxel correlation, while the squares show the correlation after line-of-sight integration. Right: scale-dependent correlation coefficient $r(k)$ between the reconstructed and true velocity fields at selected redshifts and neutral fractions.}
    \label{fig:velocity_correlation}
\end{figure*}

We quantify the accuracy of the reconstructed line-of-sight velocity field by comparing it to the true velocity from the simulation. Fig.~\ref{fig:velocity_correlation} presents the correlation coefficient between the true and reconstructed velocities as a function of the mean neutral fraction $\langle x_{\rm HI} \rangle$, shown scale-averaged (left) and scale-dependent (right). The figure shows the correlation coefficients for both the full three-dimensional velocity field and its line-of-sight projection.

For both the three-dimensional and projected velocity fields, we observe the systematic behaviour discussed in Section~\ref{subsec:21cm_vel_reconstruction}. At early times, when the neutral fraction is nearly homogeneous and $R(k,z) \approx 0$ in Equation~\eqref{eq:vrec_bias_ratio}, the \tcm field traces the matter overdensity and the reconstructed velocity is proportional to the true velocity with the same sign. As a result, the correlation coefficient is close to unity. As reionization progresses, ionization fluctuations become increasingly dominant and $R(k,z)$ decreases. The proportionality factor $(1+R)$ therefore decreases in magnitude and eventually crosses zero. At this stage, the reconstructed velocity field becomes anti-correlated with the true velocity field, leading to a transition of the correlation coefficient from positive to negative values. The redshift at which the correlation crosses zero directly traces the epoch when ionization fluctuations begin to dominate over density fluctuations.

There is a direct relationship between $r$ and the bias factor $(1+R(k,z))$. If the linear factorization in Equation~\eqref{eq:vrec_bias_ratio} holds, the zero-crossing of $r$ in Fig.~\ref{fig:velocity_correlation} must coincide with the zero-crossing of $(1+R)$ measured directly from the simulations in Appendix~\ref{app:R_measurement}. Comparison of the two confirms this consistency: both transitions occur at $\langle x_{\mathrm{HI}}\rangle \approx 0.8$, with $(1+R)$ taken on the scales $k < 0.3\,\hmpc$ that dominate the velocity. The agreement validates the linear bias model on the scales of interest and sets up the cross-correlator results in Section~\ref{subsec:cross_correlator_evolution}, where the same sign reversal carries through from the reconstructed velocity field to the reconstructed kSZ map.

\subsection{kSZ reconstruction}
\label{subsec:cross_correlator_evolution}

Since the reconstruction can be evaluated at individual redshift slices, we can study how the kSZ cross-correlation evolves throughout the EoR. To relate simulation wavenumbers to angular scales, we use the flat-sky approximation $\ell \approx k_\perp \chi(z)$, with $k_\perp$ the wavenumber component perpendicular to the line of sight, and $\chi(z)$ the comoving distance to redshift $z$. We evaluate the cross-correlation at the multipole $\ell = 3000$, where the patchy kSZ signal is observationally most promising \citep{reichardt2021improved}. 

\begin{figure*}
    \centering
    \includegraphics[width=\textwidth]{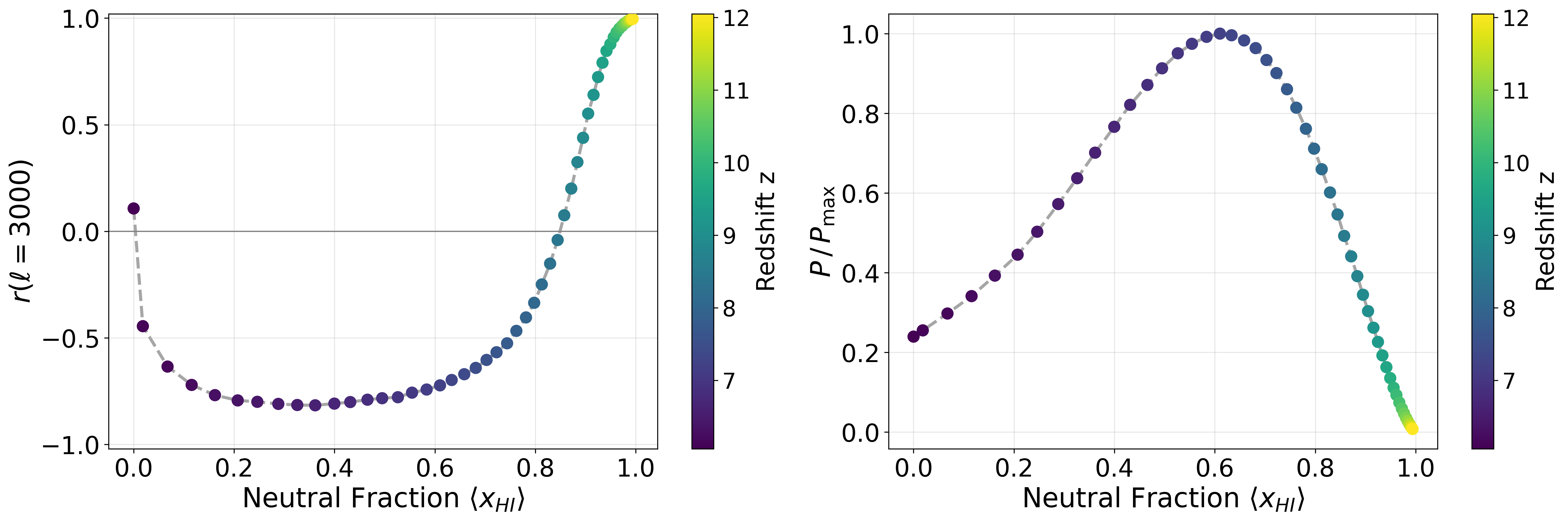}
    \caption{Left: cross-correlation coefficient $r(\ell=3000)$ between the reconstructed kSZ signal and the true kSZ map of the same redshift as a function of $\langle x_{\mathrm{HI}} \rangle$. Right: power of the true kSZ map at $\ell=3000$, normalized to peak.}
    \label{fig:cross_correlator_evolution}
\end{figure*}

Fig.~\ref{fig:cross_correlator_evolution} shows the cross-correlation coefficient $r(\ell=3000)$ between the reconstructed kSZ and the true kSZ of the same redshift (left), alongside the normalized kSZ power $P/P_{\mathrm{max}}$ (right), both as a function of $\langle x_{\mathrm{HI}} \rangle$. The cross-correlator follows the same sign evolution as the velocity reconstruction (Section~\ref{subsec:21cm_vel_reconstruction}): near-unity correlation at early times when $\delta_{21}$ traces the density, a zero-crossing at $\langle x_{\mathrm{HI}} \rangle \sim 0.85$ when ionization fluctuations begin to dominate, and anti-correlation ($r \sim -0.8$) at intermediate neutral fractions where the factor $(1+R)$ is negative (see Appendix~\ref{app:R_measurement} for direct measurements of $(1+R)$). In an observation, the reconstruction of one redshift is correlated with the full kSZ map, which also contains the kSZ from all other redshifts. This lowers the correlation, more so for redshifts that contribute little to the kSZ, but keeps its sign change. The follow-up study treats this setting, with instrumental noise and foregrounds. The redshift of the sign change depends on the reionization scenario. Appendix~\ref{app:model_dependence} shows that alternative EoR models from \textsc{21cmFAST} \citep{mesinger201121cmfast,murray202021cmfast} simulations produce distinguishable signatures in the scale-averaged correlation.
The right panel shows the kSZ power at $\ell = 3000$, normalized to its peak value. This quantifies how different stages of reionization contribute to the total observable patchy kSZ signal at the multipole where current experiments are most sensitive. The power peaks at $\langle x_{\mathrm{HI}} \rangle \sim 0.6$, in agreement with previous studies \citep{zahn2005influence, iliev2007kinetic}, when ionization fraction fluctuations are maximal.

\section{Discussion and Conclusion}
\label{sec:disc_conc}

We have demonstrated that the line-of-sight velocity field can be reconstructed from the \tcm signal with the sign preserved, and used to build a redshift-resolved reconstructed kSZ map whose cross-correlation with the simulated kSZ of the same redshift yields a non-zero first-order signal. A direct kSZ and \tcm cross-correlation vanishes due to velocity-sign cancellations in the kSZ projection. Existing approaches mitigate this by squaring the kSZ \citep{dore2004beyond, ferraro2016kinematic, hill2016kinematic, ma2018measuring, la2022prospects} or both fields \citep{zhou2025prospects}, at the cost of velocity-sign and phase information. Our method preserves both, and is complementary to quadratic-estimator approaches \citep{hotinli2022reconstructing}.

The linear factorization $\mathbf{v}_{21} \approx (1+R(k,z))\,\mathbf{v}$ underlying the reconstruction is verified by direct simulation measurement of $(1+R(k,z))$ in Appendix~\ref{app:R_measurement}. Its redshift evolution captures the density-to-ionization transition in the \tcm signal and drives the sign-flip in the cross-correlator (Fig.~\ref{fig:cross_correlator_evolution}). Overdense regions ionize first in inside-out reionization, $\delta x_{\mathrm{HI}}$ becomes anti-correlated with $\delta_{\rm b}$, and $(1+R)$ turns negative, with the larger scales crossing zero first. Across three \textsc{21cmFAST} reionization scenarios (Appendix~\ref{app:model_dependence}), the redshift of the sign-flip and the amplitude at each redshift change with the reionization history, making the cross-correlator a potential estimator for probing the EoR.

This study operates under idealized assumptions. In real applications, \tcm data are contaminated by foregrounds, instrumental noise, and systematics. Foreground removal suppresses large-scale line-of-sight modes that carry much of the information needed for velocity reconstruction, complicating the reconstruction which propagates into the cross-correlator. Our linear method cannot recover modes once they are removed by the foreground filter; this motivates filtering the noise from the data or exploring alternative reconstruction techniques in the follow-up study. Isolating the patchy kSZ from CMB temperature maps additionally requires filtering against primary anisotropies and other secondary contributions; on the scales where the kSZ peaks ($\ell \sim 2000$--$4000$), the lensed primary CMB exceeds the patchy kSZ by roughly an order of magnitude at $\ell \approx 3000$ \citep{lewis2006weak}, mitigable with joint-inference and delensing frameworks \citep{bianchini2023inference, darwish2025optimal}. Also we focus only on velocity reconstruction here; a complete reconstruction would additionally recover the ionized fraction and density fields, which are in principle encoded in the \tcm signal \citep{bidenko2024inferring}. Addressing these realistic observation noise, exploring alternative reconstruction techniques, and incorporating the full electron-momentum and ionization fraction reconstruction is the focus of a follow-up study, which compares the reconstruction with the full kSZ map of an observation and will also include the post-reionization homogeneous contribution to the kSZ signal. That contribution adds variance to the cross-correlation but little signal.

This work demonstrates that a field-level first-order cross-correlator between a reconstructed and observed kSZ map carries a non-zero signal that probes the timing and morphology of the EoR. The amplitude and zero-crossing redshift jointly encode the reionization history, which sets a baseline for the realistic case to be addressed in follow-up work.

\section*{Acknowledgements}
The authors would like to thank Alexandru Stoica for his valuable contributions to the model comparison analysis, Steven Murray for his comments on the manuscript, and Ivan Nikoli\'{c} for his help with the kSZ signal. SZ acknowledges support from the Israel Science Foundation (grant no. 1388/24). We thank Stellenbosch University for funding support. Y.-Z. Ma acknowledges the support from South Africa's National Research Foundation under Grants No.~150580, No.~CHN22111069370 and No.~ERC250324306141. 

\section*{Data Availability}
The \textsc{grizzly} simulation outputs analysed in this work were generated by R. Ghara and are available on reasonable request. The analysis code used to produce the results in this paper is publicly available at \url{https://github.com/jeltebottema/kSZ-reconstruction}.

\bibliographystyle{mnras}
\bibliography{bibliography}

\appendix

\section{Source model}
\label{app:source_model}

The \textsc{grizzly} simulation used in this work adopts the fiducial source model of \citet{shaw2025asking}, summarized here for completeness. The dark-matter density fields and halo catalogues are taken from the \textsc{PRACE4LOFAR} project, generated with the $N$-body code \textsc{cubep$^3$m} \citep{harnois2013high} in a comoving volume of $(500\,\mpch)^{3}$ gridded into $600^{3}$ voxels. Haloes are identified with a spherical-overdensity finder \citep{watson2013halo}, yielding a minimum resolved halo mass of $M_{\mathrm{halo,min}} \simeq 10^{9}\,M_{\odot}$, corresponding to approximately 25 dark-matter particles. A total of 63 coeval dark-matter snapshots are produced between $6.1 \lesssim z \lesssim 15.6$, separated by an equal time interval of $11.4\,\mathrm{Myr}$.

All haloes with mass above $10^{9}\,M_{\odot}$ are assumed to host UV photon-emitting galaxies. The stellar mass of a galaxy is related to its host halo mass through $M_{\star} \propto M_{\mathrm{halo}}^{\alpha_{s}}$, where $\alpha_{s} = 1 + \alpha_{\star} + \alpha_{\mathrm{esc}}$ combines the power-law indices of the halo-mass dependence of the star-formation rate and of the UV escape fraction \citep[e.g.][]{park2019inferring}. The fiducial model corresponds to $\alpha_{s} = 1$, and the ionization efficiency $\zeta$ is held constant throughout the simulation and tuned such that reionization ends at $z \sim 6$. The resulting history proceeds in an inside-out fashion, with overdense regions ionizing first. We refer the reader to Section~4.1 of \citet{shaw2025asking} and to \citet{ghara201521, Ghara2018} for further details of the \textsc{grizzly} algorithm and its implementation of the source model.

\section{Measured ionization-to-density ratio}
\label{app:R_measurement}

\begin{figure}
    \centering
    \includegraphics[width=\columnwidth]{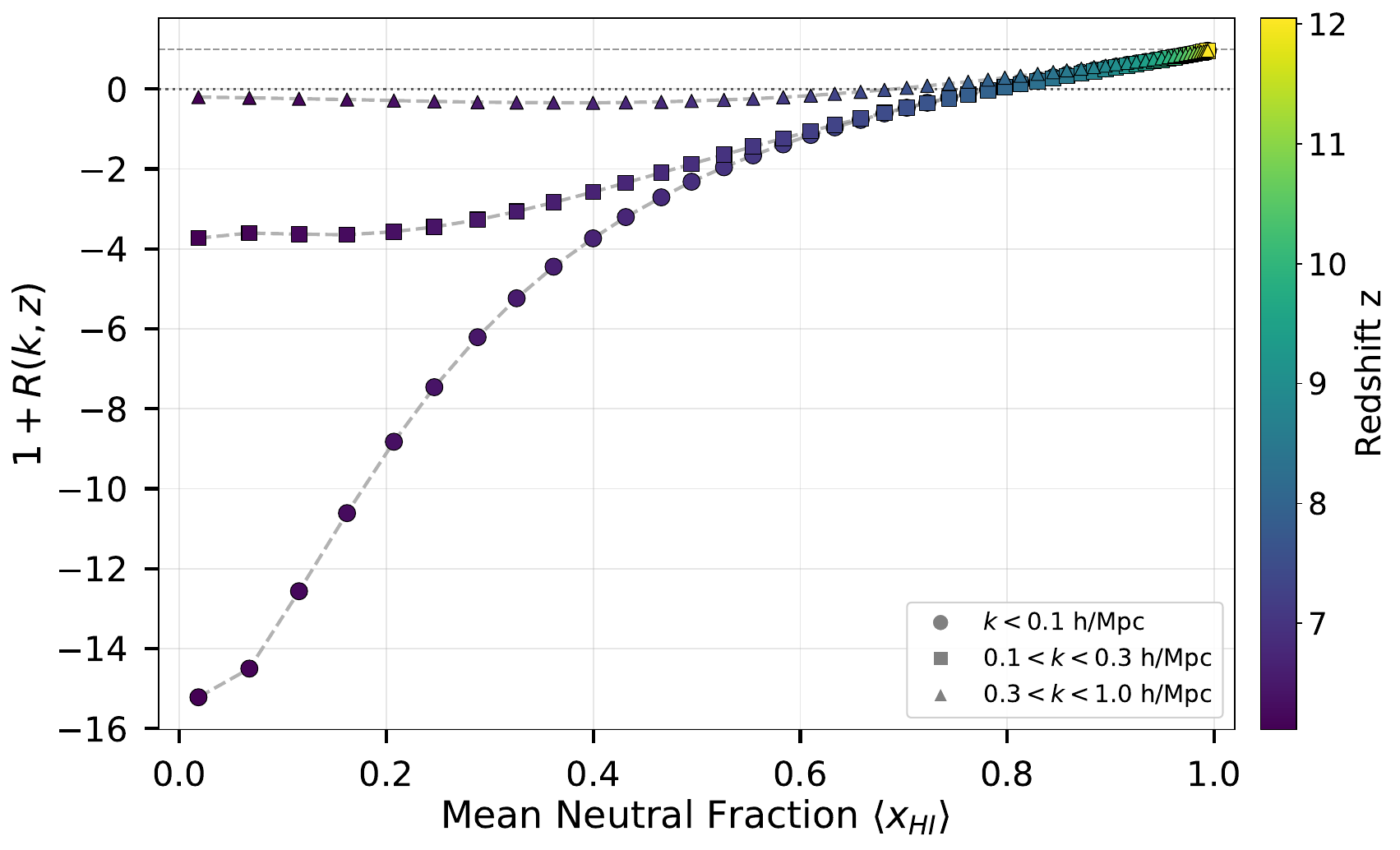}
    \caption{The effective 21\,cm bias factor $(1+R)$ as a function of $\langle x_{\mathrm{HI}}\rangle$, averaged over three scale bins: large scales ($k < 0.1\,\hmpc$, circles), intermediate scales ($0.1 < k < 0.3\,\hmpc$, squares), and small scales ($0.3 < k < 1.0\,\hmpc$, triangles). Colours indicate redshift. The horizontal dashed lines mark $(1+R)=1$ (perfect density tracing) and $(1+R)=0$ (zero-crossing).}
    \label{fig:one_plus_R_vs_xHI}
\end{figure}

To validate the linear factorization in Equation~\eqref{eq:delta21_bias_main}, we measure the effective bias factor $(1+R(k,z))$ directly from the simulations, where $R(k,z)$ is the ionization-to-density ratio. Fig.~\ref{fig:one_plus_R_vs_xHI} shows $(1+R)$ averaged over three scale bins as a function of the mean neutral fraction. Before reionization, $(1+R)$ is near unity for all scales, confirming that the \tcm field traces the matter density. As reionization proceeds, $(1+R)$ decreases and crosses zero at $\langle x_{\mathrm{HI}}\rangle \approx 0.79$ for $k < 0.3\,\hmpc$ and at $0.69$ for $0.3 < k < 1\,\hmpc$, with large scales turning negative first. The increasingly negative values at low neutral fractions reflect the growing dominance of ionization fluctuations, which cause the reconstructed velocity to reverse sign relative to the true velocity field (Equation~\eqref{eq:vrec_bias_ratio}).

\begin{figure*}
    \centering
    \includegraphics[width=\textwidth]{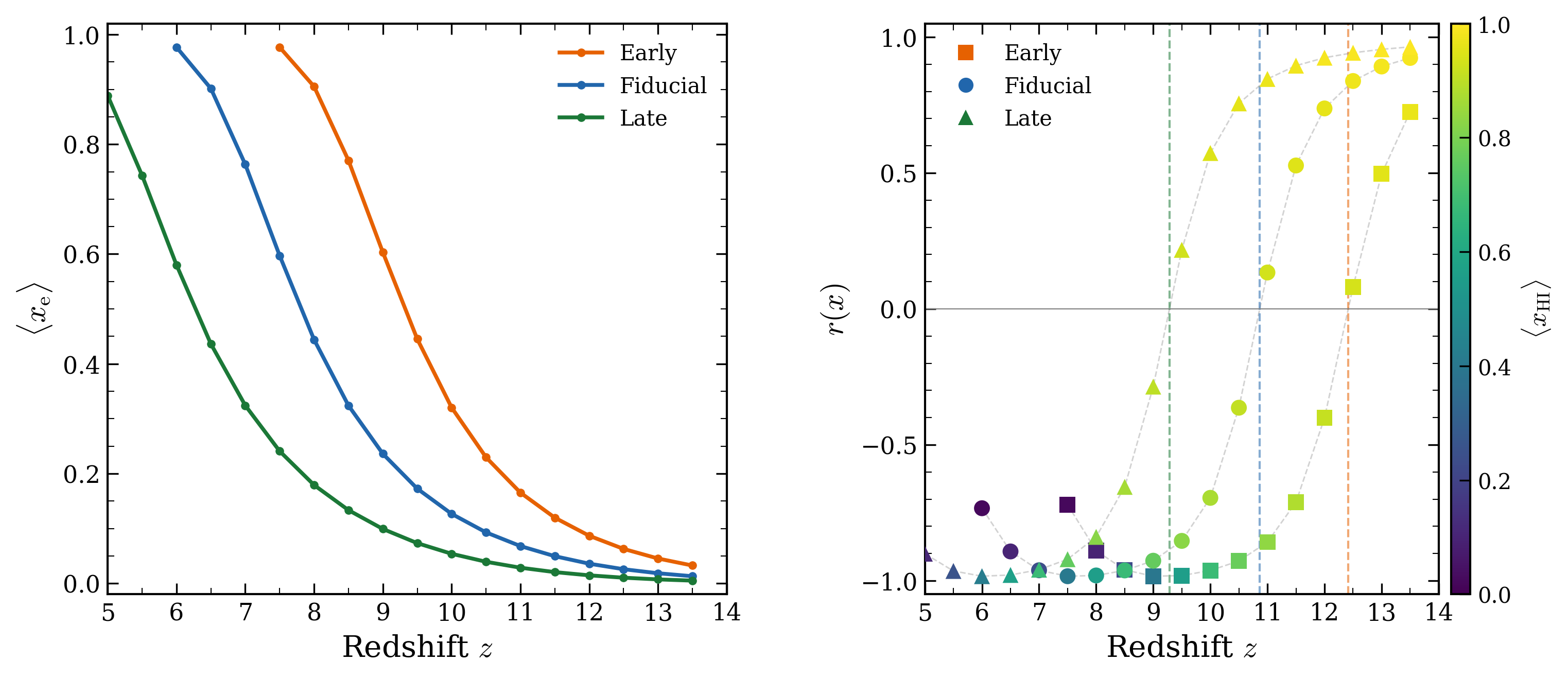}
    \caption{Model dependence of the kSZ cross-correlation for three \textsc{21cmFAST} reionization scenarios. Left: ionization history $\langle x_{\rm e}\rangle$ as a function of redshift for the early (orange), fiducial (blue), and late (green) models. Right: scale-averaged Pearson correlation coefficient $r$ between the true and reconstructed integrated kSZ maps as a function of redshift, with points coloured by $\langle x_{\mathrm{HI}}\rangle$. Dashed vertical lines mark the zero-crossing of $r$ for each model; the horizontal grey line indicates $r=0$.}
    \label{fig:model_dependence}
\end{figure*}

\section{Model dependence of the cross-correlation}
\label{app:model_dependence}

We repeat the cross-correlation analysis of Section~\ref{sec:results} using three EoR models generated with \textsc{21cmFAST} \citep{mesinger201121cmfast, murray202021cmfast}, as described in Section~\ref{subsec:simulation}. The fiducial model uses the \textsc{21cmFAST} defaults ($\log_{10}f_{*,10}=-1.30$, $\log_{10}f_{\mathrm{esc},10}=-1.00$, $\log_{10}M_{\mathrm{turn}}=8.70$) and reaches its reionization midpoint at $z\approx7.8$. The early model ($-1.15$, $-0.85$, $8.55$) shifts the midpoint to $z\approx9.3$, while the late model ($-1.45$, $-1.15$, $8.85$) delays it to $z\approx6.3$. For each model, the true and reconstructed kSZ maps are computed at redshift snapshots starting from $13.5$ in steps of $\Delta z=0.5$, down to $\langle x_{\mathrm{HI}}\rangle \approx 0.03$, or to $z = 5$ for the late model.

Fig.~\ref{fig:model_dependence} summarises the results. The left panel shows the ionization history for each model. The right panel presents the scale-averaged Pearson correlation coefficient $r$ between the true and reconstructed integrated kSZ maps as a function of redshift, with points coloured by the mean neutral fraction $\langle x_{\mathrm{HI}}\rangle$. Dashed vertical lines mark the zero-crossing of $r$ for each model. All three models exhibit the characteristic transition from positive to negative correlation. Models that reionize earlier cross $r=0$ at higher redshift, while models that reionize later cross at lower redshift. This demonstrates that the cross-correlation signature encodes astrophysical information and could, in principle, be used to constrain the reionization history.

\bsp
\label{lastpage}
\end{document}